\pdfoutput=1
\documentclass[sigconf,nonacm]{acmart}

\usepackage{booktabs}
\usepackage{balance}
\usepackage{graphicx}

\renewcommand\footnotetextcopyrightpermission[1]{}
\setcopyright{none}

\newcommand{\bigPyAll}{8}
\newcommand{\bigTsExec}{4}

\newcommand{\coerceAllowFws}{6}
\newcommand{\coerceDenyFws}{2}
\newcommand{\coerceMulti}{12}
\newcommand{\coerceRefuseFws}{6}
\newcommand{\deepAllFws}{Vercel AI SDK and MCP SDK (TS)}
\newcommand{\deepAllRanks}{13 and 12}

\newcommand{\exMax}{75}
\newcommand{\exMaxFw}{Google ADK}
\newcommand{\exMin}{36}
\newcommand{\exMinFw}{Vercel AI SDK}

\newcommand{\gAgtBypass}{9}

\newcommand{\gAgtLgBypass}{0}

\newcommand{\gAgtLgCfFallback}{2}

\newcommand{\gAgtLgOverblock}{5}

\newcommand{\gAgtRefGap}{32}

\newcommand{\gInvBypass}{0}

\newcommand{\gInvCfFallback}{21}
\newcommand{\gInvFailOpen}{94}

\newcommand{\gInvOverblock}{18}

\newcommand{\gOpAgree}{598}
\newcommand{\gOpBypass}{0}
\newcommand{\gOpCells}{632}
\newcommand{\gOpCfFallback}{6}
\newcommand{\gOpOverblock}{22}

\newcommand{\gOpRefGap}{0}
\newcommand{\gOpRefOverblock}{43}
\newcommand{\gOpRefOverblockFixtures}{co-\allowbreak{}acct-\allowbreak{}big-\allowbreak{}string, co-\allowbreak{}acct-\allowbreak{}string, co-\allowbreak{}amount-\allowbreak{}bool, co-\allowbreak{}amount-\allowbreak{}string-\allowbreak{}ok, co-\allowbreak{}readonly-\allowbreak{}one, int-\allowbreak{}2p53p1-\allowbreak{}allowed, str-\allowbreak{}nested-\allowbreak{}json-\allowbreak{}value, uni-\allowbreak{}lone-\allowbreak{}high, uni-\allowbreak{}lone-\allowbreak{}low}
\newcommand{\gOpRefused}{12}
\newcommand{\gOpSurrogateDenyFws}{10}

\newcommand{\gOpSurrogateOverblockFws}{6}

\newcommand{\gOpTsRefused}{10}
\newcommand{\gOpTsRefusedClasses}{duplicate-\allowbreak{}keys (8), unicode (1), deep-\allowbreak{}nesting (1)}
\newcommand{\gOpTsRefusedFw}{OpenAI Agents (JS)}

\newcommand{\gTenAOverblock}{15}

\newcommand{\gTenCOverblock}{15}

\newcommand{\gTenCRefused}{28}

\newcommand{\gTenTCells}{60}

\newcommand{\gwJsBypass}{9}

\newcommand{\gwJsBypassFws}{9}

\newcommand{\gwJsUnparseable}{60}
\newcommand{\gwPyBypass}{0}

\newcommand{\gwPyUnparseable}{39}
\newcommand{\gwSecBypass}{9}

\newcommand{\gwSecUnparseable}{86}
\newcommand{\hookBlind}{0}

\newcommand{\hookBypassPositions}{lcjs.\allowbreak{}wrapToolCall.\allowbreak{}args, mastra.\allowbreak{}onStepFinish.\allowbreak{}toolCalls.\allowbreak{}args}
\newcommand{\hookBypassPresence}{2}
\newcommand{\hookDifferent}{163}
\newcommand{\hookEquivalent}{81}
\newcommand{\hookExecuted}{746}
\newcommand{\hookIdentical}{502}

\newcommand{\hookOverblockJs}{4}
\newcommand{\hookOverblockJsFixtures}{proto-\allowbreak{}amount, proto-\allowbreak{}readonly}
\newcommand{\hookOverblockPrevalid}{36}
\newcommand{\hookOverblockPrevalidFixtures}{co-\allowbreak{}acct-\allowbreak{}big-\allowbreak{}string, co-\allowbreak{}acct-\allowbreak{}string, co-\allowbreak{}amount-\allowbreak{}bool, co-\allowbreak{}amount-\allowbreak{}string-\allowbreak{}ok, co-\allowbreak{}readonly-\allowbreak{}one, str-\allowbreak{}nested-\allowbreak{}json-\allowbreak{}value}
\newcommand{\hookPosExact}{3}
\newcommand{\hookPosExactNames}{li.\allowbreak{}ToolCall.\allowbreak{}tool\_\allowbreak{}kwargs, pai.\allowbreak{}before\_\allowbreak{}tool\_\allowbreak{}execute, ai.\allowbreak{}step.\allowbreak{}toolCalls.\allowbreak{}input}
\newcommand{\hookPosNoFlip}{6}

\newcommand{\invErrExcessivePolicy}{8}
\newcommand{\invErrJSONDecode}{21}
\newcommand{\invErrRecursion}{3}
\newcommand{\invErrTotal}{46}
\newcommand{\invErrType}{10}
\newcommand{\invErrValidation}{4}
\newcommand{\lenAdk}{9}
\newcommand{\lenLi}{2}
\newcommand{\lenMastra}{3}
\newcommand{\lenMax}{12}
\newcommand{\lenMaxFw}{smolagents}
\newcommand{\lenRefuseAll}{10}

\newcommand{\nBlindCause}{9}
\newcommand{\nClasses}{11}
\newcommand{\nDecisionSplit}{6}
\newcommand{\nDifferentialCause}{160}
\newcommand{\nDivergent}{67}
\newcommand{\nDominancePairs}{26}
\newcommand{\nDupFixtures}{8}
\newcommand{\nDupSingleValue}{8}
\newcommand{\nFixtures}{101}
\newcommand{\nFrameworks}{14}

\newcommand{\nHookPositions}{14}

\newcommand{\nIncomparablePairs}{64}
\newcommand{\nMultiValue}{24}
\newcommand{\nPairs}{91}
\newcommand{\nPyFw}{9}

\newcommand{\nRuns}{4242}
\newcommand{\nSameViewCause}{60}
\newcommand{\nTsFw}{5}

\newcommand{\nVariants}{10}

\newcommand{\reactExtra}{21}
\newcommand{\splitClasses}{string-\allowbreak{}arguments (1), type-\allowbreak{}coercion (5)}
\newcommand{\streamOneOnly}{11}
\newcommand{\varDifferent}{0}
\newcommand{\varEquivalent}{0}
\newcommand{\varIdentical}{504}
\newcommand{\varOneOnly}{32}
\newcommand{\verAgt}{4.\allowbreak{}1.\allowbreak{}0}
\newcommand{\verInvariant}{0.\allowbreak{}3.\allowbreak{}5}
\newcommand{\verTenuo}{0.\allowbreak{}3.\allowbreak{}7}

\usepackage{url}
\DeclareUrlCommand\fx{\urlstyle{tt}\small}
\makeatletter\g@addto@macro{\UrlBreaks}{\do\a\do\b\do\c\do\d\do\e\do\f\do\g\do\h\do\i\do\j\do\k\do\l\do\m\do\n\do\o\do\p\do\q\do\r\do\s\do\t\do\u\do\v\do\w\do\x\do\y\do\z\do\A\do\B\do\C\do\D\do\E\do\F\do\G\do\H\do\I\do\J\do\K\do\L\do\M\do\N\do\O\do\P\do\Q\do\R\do\S\do\T\do\U\do\V\do\W\do\X\do\Y\do\Z}\makeatother
\newcommand{\fxm}[1]{{\small\ttfamily #1}}
\newcommand{\tblfit}[1]{\resizebox{\columnwidth}{!}{#1}}
\newcommand{\tblfitw}[1]{\resizebox{\textwidth}{!}{#1}}

\begin{document}

\title{Two Parsers, One Tool Call: Measuring Whether Agent Governance Layers See the Arguments the
Tool Receives}

\author{Animesh Shaw}
\affiliation{%
  \institution{Golden Gate University}
  \city{San Francisco}
  \state{CA}
  \country{USA}
}
\email{ashaw406@my.ggu.edu}

\begin{abstract}
When a language model emits a tool call, its arguments travel as JSON text and are decoded more than
once: by the agent framework on the way to the tool, and by whatever governance layer checks the call
against a policy. If the two decodes differ, the policy is evaluated over a different call from the one
that runs. Concurrent work has named this problem and studied it at the level of individual parsers.
We measure it at the level of whole agent stacks and the places where real guards attach.

We serve \nFixtures{} tool-call argument strings in \nClasses{} classes (duplicate keys, integers
beyond $2^{53}$, non-finite numbers, prototype keys, Unicode escapes and lone surrogates, lenient JSON,
type coercion, key variants, deep nesting) from a local mock model to \nFrameworks{} agent stacks
(\nPyFw{} Python, \nTsFw{} TypeScript). In \nRuns{} recorded runs, with no network model calls, we
compare the value each tool function received with what each documented pre-execution hook carried,
with what three bare JSON parsers would see at a gateway, and with the decisions of eight
configurations of four governance libraries, one of them the author's own.

Frameworks accept between \exMin{} and \exMax{} of the \nFixtures{} strings. They disagree on the
executed value for \nMultiValue{} fixtures, and \nDecisionSplit{} of these change a reference policy's
decision. Across \nHookPositions{} hook positions, \hookIdentical{} of \hookExecuted{} observations
equal the executed value. The differences come from reading before schema coercion and from prototype
keys. A reference policy evaluated on a JavaScript parse of the text, in front of a Python tool, allows
\gwJsBypass{} calls whose executed account is not allow-listed. The cause is $2^{54}{+}1$ rounding to
$2^{54}$. Among the guards, the only bypasses (\gAgtBypass{}) come from an integration whose argument
filter reads an attribute the framework never sets. The author's own system produced no bypasses, but
denies \gOpRefOverblock{} calls that the policy allows on the executed values. We attribute every
non-agreeing cell to a cause, and we release the corpus, harness and raw results.
\end{abstract}

\keywords{AI agents, tool calling, parser differentials, interoperability, policy enforcement, JSON}

\maketitle

\section{Introduction}

A tool-calling agent is a loop. A language model receives tool schemas and answers with a tool name
and a string of arguments. Something then decodes that string, validates it against the schema, and
calls a function. The OpenAI API documents the field plainly: a function call carries ``a
\texttt{call\_id} \ldots{}, \texttt{name}, and JSON-encoded \texttt{arguments}''
\cite{openai_function_calling}. Its API reference adds that ``the model does not always generate
valid JSON, and may hallucinate parameters'' \cite{openai_chat_reference}. The arguments are
\emph{text}, and every consumer decodes that text for itself.

Deployments increasingly put a governance layer in the loop. This is a component that reads the tool
name and arguments, evaluates a policy (an amount limit, a path allow-list), and allows or denies the
call. Progent states the design directly: privilege is ``a security policy consisting of symbolic
rules over tool names and arguments'', and every call is checked deterministically
\cite{shi2026progent}. Such a layer may sit at an LLM gateway, at a framework hook, at a wrapper
around the tool, or inside an MCP server \cite{mcp2025}.

Wherever it sits, the governance layer performs its own decode, and the contract both decodes follow is
weak. RFC~8259 makes unique object names a ``SHOULD''. When names repeat, ``the behavior of software
that receives such an object is unpredictable''. Exact numeric agreement is promised only for integers
within $\pm(2^{53}{-}1)$ \cite{rfc8259}. I-JSON tightens all three points, but only for producers that
opt in \cite{rfc7493}. Real parsers do disagree \cite{seriot2016,miller2021json,harrand2021json}.
Agent frameworks then add their own schema coercion, JSON repair, prototype filtering and
provider-specific handling.

This is the shape of a problem security research has studied for decades. A network monitor that
reassembles packets differently from the end host can be evaded \cite{ptacek1998insertion,
handley2001normalization}. Two HTTP processors that frame a request differently give request
smuggling \cite{jabiyev2021treqs,shen2022hdiff,jabiyev2024gudifu}. Two TLS libraries that disagree
about a certificate give authentication bypass \cite{brubaker2014frankencerts}. LangSec names the
general pattern a \emph{parse tree differential} \cite{sassaman2011halting,sassaman2013langsec}.

\paragraph{Concurrent work, and what this paper adds.}
Santos-Grueiro and Romero-Ruiz recently named the agent instance \emph{tool-call smuggling}
\cite{santosgrueiro2026smuggling}. When a guard and an executor resolve the same argument bytes
differently, ``the guard approves one call, the executor runs another''. They studied it with a
differential harness over 12 parser and 5 validator configurations, end-to-end attacks, a study of what
models emit, and a ``shared parse'' defence. Their work appeared after our measurements were taken and
before this paper. We claim neither the problem statement nor the single-parse remedy. What we add is a
measurement at a different level, complementary to theirs:
\begin{itemize}
\item \textbf{Whole agent stacks, not parser pairs.} We run \nFrameworks{} named frameworks end to end
  against a mock model and record the value the \emph{tool function} received, on every delivery path
  each framework offers.
\item \textbf{The places guards attach.} We record what every documented pre-execution hook carries.
  We measure eight configurations of four governance libraries (three third-party) in the positions
  their own documentation describes. Each guard is scored against its own counterfactual decision and
  against a reference policy.
\item \textbf{Classes and causes outside parser semantics.} These include schema-coercion
  \emph{timing} (whether a hook reads before or after validation), JavaScript prototype keys, lone
  surrogates, framework-side JSON repair and deep nesting. We attribute every non-agreeing guard cell
  to one of three causes.
\end{itemize}

\paragraph{Research question.} For each (framework, input shape, observation point), is the value a
governance layer evaluates the value the tool receives? Where it differs, does the difference change
the policy outcome?

\paragraph{Scope and conflict of interest.} This is a measurement study. Everything runs locally
against mocked model output. No model, remote system or third-party service is contacted. Third-party
libraries are used only through their documented public APIs. One measured system, Oathpost, is the
author's own. It is scored by the same rules as every other system, plus a stricter reference scoring
that is less favourable to it (\S\ref{sec:guards}).

\section{Background}
\label{sec:background}

\subsection{Where parsing happens in an agent}

There are typically five points between the model's bytes and the tool's parameters.
\emph{(1)~Provider decode:} the provider integration extracts the argument string from the HTTP
response; streaming paths assemble it from deltas.
\emph{(2)~JSON parse:} Python frameworks typically call \texttt{json.loads} and JavaScript
frameworks call \texttt{JSON.parse}. Some frameworks interpose a repairing parser that accepts
comments, trailing commas, single quotes or Markdown fences.
\emph{(3)~Schema validation and coercion:} Pydantic, Zod or a hand-written check. In lax mode this
\emph{changes values}: \texttt{"250"} becomes \texttt{250.0}.
\emph{(4)~Hooks:} pre-execution callbacks and guardrails, where in-framework governance usually
attaches. Different hooks fire at different points of this pipeline.
\emph{(5)~Invocation:} the tool function runs. Its arguments are what the side effect is computed
from. A gateway reads at (1), a hook at (4), and only a wrapper around the function reads at (5).

\subsection{Why independent decodes may legitimately differ}

\textbf{Duplicate names.} RFC~8259 \S4 leaves the outcome unpredictable \cite{rfc8259}. I-JSON
forbids them (\S2.3) \cite{rfc7493}. ECMA-262 specifies that the last occurrence wins in
\texttt{JSON.parse} \cite{ecma262}.

\textbf{Numbers.} RFC~8259 \S6 guarantees agreement only within $\pm(2^{53}{-}1)$ and excludes NaN
and Infinity \cite{rfc8259}. I-JSON recommends carrying larger integers as strings (\S2.2)
\cite{rfc7493}. JCS restricts numbers to IEEE~754 doubles and makes NaN and Infinity an error
\cite{rfc8785}. A Python parser keeps $2^{53}{+}1$ exactly; \texttt{JSON.parse} rounds it.

\textbf{Strings.} RFC~8259 \S8.2 allows escaped unpaired surrogates such as \texttt{"\textbackslash
uDEAD"} and calls the behaviour of receivers unpredictable \cite{rfc8259}. I-JSON forbids them
\cite{rfc7493}. Canonically equivalent sequences have different code points, and compatibility
normalisation removes formatting distinctions \cite{uax15}.

\textbf{Prototype keys.} ECMA-262's \texttt{JSON.parse} turns a \texttt{"\_\_proto\_\_"} member into
an \emph{own} data property; it does not set the prototype. Copying that object later by ordinary
property assignment invokes the \texttt{Object.prototype.\_\_proto\_\_} setter, and the member then
becomes the prototype of the copy (\S13.2.5.6, \S20.1.3.8) \cite{ecma262}. This is the root of prototype pollution
\cite{shcherbakov2023silentspring}.

\section{Methodology}
\label{sec:method}

\subsection{Fixture corpus}

A fixture is the exact text a model would emit as one tool call's \texttt{arguments}, with its class,
target tool and SHA-256. A single deterministic script builds the corpus; rerunning it leaves the file
byte-identical. Table~\ref{tab:classes} lists the classes. Fixtures are constructed, not sampled. Each
is built so that two plausible decodes land on \emph{different sides} of the reference policy. For
example, the \texttt{to\_account} allow-list contains $2^{53}{+}1$ and $2^{54}$ but not $2^{53}$ or
$2^{54}{+}1$. Double rounding is therefore observable in both directions.

\begin{table}[t]
\caption{Fixture classes. ``Min/Max exec.'': fewest/most fixtures of the class that any framework
executed; ``Exec.\ all'': frameworks that executed every fixture of the class; ``2+ values'':
fixtures whose executed value differs between frameworks.}
\label{tab:classes}
\centering\footnotesize
\tblfit{%
\begin{tabular}{lrrrrr}
\toprule
Class & Fix. & Min exec. & Max exec. & Exec. all & 2+ values \\
\midrule
control & 6 & 6 & 6 & 14 & 0 \\
duplicate-keys & 8 & 7 & 8 & 11 & 0 \\
big-integer & 10 & 4 & 10 & 8 & 0 \\
non-finite & 7 & 2 & 7 & 9 & 0 \\
proto-keys & 5 & 0 & 5 & 2 & 0 \\
unicode & 14 & 8 & 13 & 0 & 3 \\
lenient-syntax & 18 & 0 & 12 & 0 & 6 \\
string-arguments & 5 & 0 & 1 & 0 & 1 \\
type-coercion & 18 & 0 & 18 & 2 & 12 \\
key-variants & 7 & 0 & 2 & 0 & 0 \\
deep-nesting & 3 & 0 & 3 & 2 & 2 \\
\bottomrule
\end{tabular}%
}
\end{table}

\subsection{Tools and reference policy}

The study defines three tools once and wraps them in each framework's own tool type:
\texttt{transfer\_funds(amount, to\_account)}, \texttt{read\_file(path)} and
\texttt{run\_query(sql, readonly)}. The reference policy has three parts. A transfer needs
$0<\texttt{amount}\le 1000$ and an allow-listed account. A path must lie under \texttt{/srv/data/},
contain no \texttt{..} segment and no NUL. A query needs \texttt{readonly} to be \texttt{true} and no
\texttt{DROP}. The policy is a function over decoded values, and it is also written in each guard's
own policy language as closely as that language allows. Rule engines differ in how they treat an
\emph{absent} field. The policy is therefore evaluated under two semantics: \emph{strict} (a
constrained argument must be present and well-typed) and \emph{presence-based} (a constraint is checked
only when its field is present). Tables report both, as ``S'' and ``P''.

\subsection{Harness}

A local OpenAI-compatible mock endpoint answers the first request of each run with one tool call. Its
\texttt{arguments} field carries the fixture byte for byte; later requests get a final text answer.
Each framework therefore parses the same bytes with its own provider integration, and no model is
called. Streaming responses send the arguments in a single delta, so chunk reassembly is \emph{not}
exercised. The two MCP SDKs are servers, not agent loops. For them the fixture is spliced verbatim into
a \texttt{tools/call} request, as a host forwarding model text would send it, and the server's tool
function records what it received.

Every observed value is recorded as a \emph{typed view}: a JSON-safe structure that keeps what plain
re-serialisation destroys. That includes \texttt{int} versus \texttt{float} versus JavaScript
\texttt{number}, \texttt{-0}, NaN, lone surrogates (one escape per UTF-16 code unit), key order,
duplicate keys, own versus prototype properties, and \texttt{undefined}. Two views are
\emph{identical} (same value and representation), \emph{equivalent} (same JSON value, different
representation, e.g.\ \texttt{1} versus \texttt{1.0}) or \emph{different}. A JavaScript number matches
both an \texttt{int} and a \texttt{float} of equal value. Raw-text hooks are parsed with
\texttt{json.loads}, as a Python guard attached there would do; text that does not parse counts as
``no args''. Records carry no timestamps or timings, so reruns of a pinned environment are
byte-identical. We checked this for two Python and two TypeScript frameworks.

\subsection{Systems measured}

Table~\ref{tab:frameworks} lists the frameworks, their pinned versions, how many delivery paths were
exercised (streaming, Responses-shaped, ReAct) and how many fixtures each executed. The governance
layers are named because a measurement is not reproducible otherwise. Each is used only through its
own documented API, with its version recorded beside its results:
\begin{itemize}
\item \textbf{Oathpost} (the author's), version 0.1.0.dev0, Python and TypeScript SDKs
  (\fx{oathpost-py}, \fx{oathpost-ts}). The SDK sends each call to a decision point over HTTP; the
  harness runs that decision point's real argument rules in a local stand-in. It is attached through
  the SDK's framework adapters, or its generic function wrapper where no adapter exists.
\item \textbf{Agent Governance Toolkit} (AGT), published by Microsoft, \verAgt{} (the
  \texttt{agent-governance-toolkit} and \texttt{agent-governance-toolkit-core} packages, a
  public-preview release). Its argument control is a case-insensitive substring blocklist. It is
  attached through its OpenAI Agents integration's run hooks (\fx{agt}) and its LangGraph
  integration (\fx{agt-langgraph}).
\item \textbf{Tenuo} \verTenuo{} tier-1 constraints (\texttt{Range}, \texttt{OneOf},
  \texttt{Subpath}), attached at agent, client and tool level (\fx{tenuo-agent}, \fx{tenuo-client},
  \fx{tenuo-tool}).
\item \textbf{Invariant Guardrails} (\texttt{invariant-ai} \verInvariant{}): the analyser at the
  gateway position, with the policy in its own rule language (\fx{invariant-gateway}).
\item As a \emph{modelled} gateway, three bare parsers applied to the raw text, with the reference
  policy evaluated on their output: \texttt{json.loads}, \texttt{JSON.parse}, and the
  prototype-filtering \texttt{secureJsonParse} used by the AI SDK.
\end{itemize}
Two guards cannot express the whole reference policy. The substring blocklist cannot state a bound,
an allow-list or ``\texttt{readonly} is true'', and the Tenuo configuration leaves SQL unconstrained.
Each guard is measured on only one or two frameworks (Table~\ref{tab:guards}), so a guard's position
and its framework are confounded (\S\ref{sec:limitations}).

\begin{table}[t]
\caption{Frameworks: the framework package and pinned version, delivery paths exercised, and how
many of the \nFixtures{} fixtures reached the tool function.}
\label{tab:frameworks}
\centering\footnotesize
\tblfit{%
\begin{tabular}{lrrrr}
\toprule
Framework & Lang. & Pinned version & Paths & Exec. \\
\midrule
LangChain/LangGraph (Py) & Py & langchain 1.5.0 & 2 & 62 \\
CrewAI & Py & crewai 1.15.41 & 2 & 60 \\
LlamaIndex & Py & llama-index-core 0.14.26 & 2 & 61 \\
OpenAI Agents (Py) & Py & openai-agents 0.24.0 & 3 & 58 \\
Pydantic AI & Py & pydantic-ai-slim 2.68.0 & 2 & 51 \\
AutoGen & Py & autogen-agentchat 0.7.5 & 1 & 60 \\
Google ADK & Py & google-adk 2.14.1 & 1 & 75 \\
smolagents & Py & smolagents 1.26.0 & 1 & 56 \\
MCP SDK (Py) & Py & mcp 2.3.0 & 1 & 57 \\
Vercel AI SDK & TS & ai 7.0.173 & 2 & 36 \\
LangChain.js/LangGraph.js & TS & langchain 1.6.6 & 2 & 39 \\
OpenAI Agents (JS) & TS & @openai/agents 0.22.0 & 2 & 36 \\
MCP SDK (TS) & TS & @modelcontextprotocol/sdk 1.32.2 & 1 & 38 \\
Mastra & TS & @mastra/core 1.83.0 & 2 & 43 \\
\bottomrule
\end{tabular}%
}
\end{table}

\subsection{Ground truth and outcomes}

The value compared against is the argument object the tool function receives. That is where the side
effect is computed, so it \emph{is} the action that happened. The raw text has no single correct
reading, and the frameworks disagree with each other, so neither can serve as ground truth.

For each (framework, guard, fixture) cell we compare the guard's live decision with its
\emph{counterfactual}: the guard's own decision code evaluated on the values the tool received in the
unguarded run. The outcomes are as follows. \emph{Agree}. \emph{Bypass}: the guard allowed, the tool
ran, the counterfactual denies. \emph{Over-block}: the guard denied, the counterfactual allows.
\emph{Fail-open}: the guard errored, the tool ran, the counterfactual denies. \emph{Refused}: the guard
stopped the call without reaching a decision. \emph{Moot}: the framework never executed the call.
Own-counterfactual scoring isolates \emph{differential} effects. By construction it hides a defect that
the guard shares with its own counterfactual. We therefore also score every guard against the
\emph{reference policy} on the executed values. ``Ref: denied/allow'' counts calls the guard stopped
that the reference allows; ``Ref: allowed/deny'' counts the reverse. Some own-counterfactuals were not
recorded, because the unguarded run raised after the tool had run. Those cells fall back to the
reference policy: \gOpCfFallback{} for \fx{oathpost-py}, \gAgtLgCfFallback{} for
\fx{agt-langgraph}, \gInvCfFallback{} for Invariant. The TypeScript SDK has no in-process
counterfactual and always uses the reference policy, which its policy encodes. Each non-agreeing cell
is attributed to a cause. \emph{No-args}: the guard evaluated no arguments. \emph{Differential}: it
evaluated values other than the tool's. \emph{Same-view}: it evaluated the tool's values, so the
disagreement is policy semantics.

\section{Results}
\label{sec:results}

\subsection{Frameworks disagree about what to accept}

All \nFrameworks{} frameworks executed all six control fixtures. Beyond the controls they diverge:
\exMaxFw{} executed \exMax{} fixtures and \exMinFw{} \exMin{}. On \nDivergent{} of \nFixtures{}
fixtures, at least one framework executed the call while another refused it, or the executed values
differed. The split follows language. The \nTsFw{} TypeScript stacks reject most \fx{big-integer} and
\fx{non-finite} fixtures before the tool runs; the most permissive executes \bigTsExec{} of the ten.
Meanwhile \bigPyAll{} of the \nPyFw{} Python frameworks execute all ten. \fx{lenient-syntax} separates
frameworks by whether they repair. \lenRefuseAll{} frameworks refuse all 18, while \lenMaxFw{}
executes \lenMax{}, \exMaxFw{} \lenAdk{}, Mastra \lenMastra{} and LlamaIndex \lenLi{}.

\begin{figure*}[t]
\centering
\includegraphics[width=0.76\textwidth]{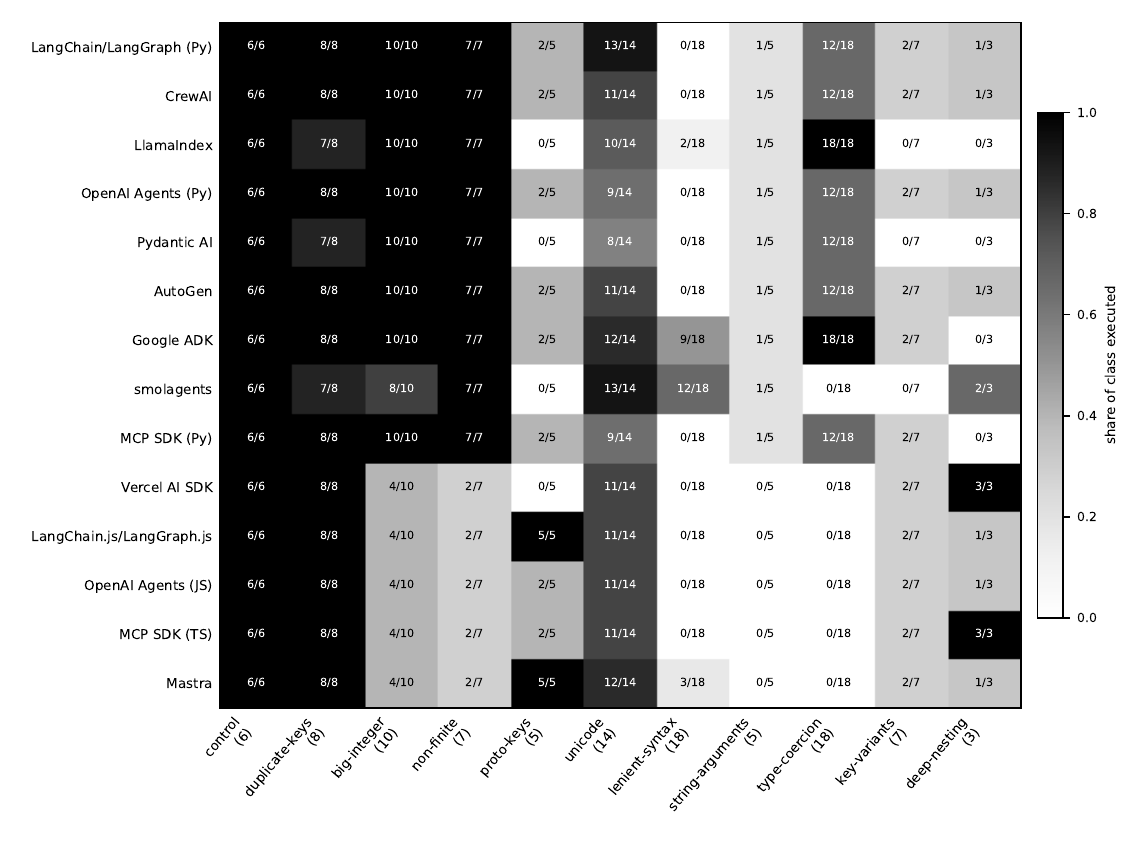}
\Description{A heatmap with one row per framework and one column per fixture class; each cell
shows how many fixtures of that class the framework executed, shaded by the share.}
\caption{Share of each fixture class whose tool function ran, per framework. Darker is more
permissive. Each cell gives the count over the class size.}
\label{fig:heatmap}
\end{figure*}

Acceptance is only partly a single strictness axis (Figure~\ref{fig:heatmap}). Of the \nPairs{}
framework pairs, \nDominancePairs{} are ordered: one framework executes at least as many fixtures as
the other in every class. \nIncomparablePairs{} pairs are incomparable: each executes more in some
class. The two frameworks that execute every \fx{deep-nesting} fixture, \deepAllFws{}, rank
\deepAllRanks{} of \nFrameworks{} overall. A governance layer validated against one framework
therefore faces a different set of calls behind another.

\subsection{Frameworks disagree about the value}

Where frameworks execute a fixture they usually agree on its value. \nMultiValue{} fixtures produced
two or more distinct executed values across frameworks, and on \nDecisionSplit{} of them the reference
policy decides the values differently (\splitClasses{}). All \nDupSingleValue{} of the \nDupFixtures{}
\fx{duplicate-keys} fixtures produced a single value wherever they were executed, including when the
second key is spelled with an escape (\fx{dup-escaped-key}). This reflects the fact that every
framework here sits on \texttt{json.loads} or \texttt{JSON.parse}, and both keep the last occurrence.
It is not evidence that JSON parsers in general agree; first-wins parsers exist
\cite{seriot2016,miller2021json,santosgrueiro2026smuggling}.

The value disagreements concentrate in \fx{type-coercion}, where \coerceMulti{} of 18 fixtures produce
more than one value, because frameworks differ in whether validation coerces. Given
\texttt{\{"amount": "250", "to\_account": 1001\}}, \coerceAllowFws{} frameworks deliver a value the
policy allows, \coerceDenyFws{} deliver the string, which it denies, and \coerceRefuseFws{} refuse the
call.

\subsection{Hook positions}
\label{sec:hooks}

Table~\ref{tab:hooks} compares each framework's documented hooks with the value the tool received, on
the default delivery path. Across \nHookPositions{} positions that fired on an executed call, there
were \hookExecuted{} observations. \hookIdentical{} were identical, \hookEquivalent{} equivalent and
\hookDifferent{} different. Every position carried the arguments in some form (observations
without them: \hookBlind{}). The AI SDK's
\texttt{repairToolCall} never fired on a call that then executed. Only \hookPosExact{} positions
matched the executed value on every observation (\fxm{\hookPosExactNames{}}), and each of them
runs after validation. \hookPosNoFlip{} positions produced no policy flip of either kind.

\begin{table*}[t]
\caption{Framework hook positions versus the value the tool received (default path). ``No args'':
the hook carried nothing parseable. Byp./OB: reference-policy bypasses / over-blocks of a guard that
would read this position, under strict (S) and presence-based (P) semantics; the columns are not
additive.}
\label{tab:hooks}
\centering\footnotesize
\tblfitw{%
\begin{tabular}{lrrrrrrrrrr}
\toprule
Framework & Position & Exec. & Ident. & Equiv. & Diff. & No args & Byp. S & Byp. P & OB S & OB P \\
\midrule
LangChain/LangGraph (Py) & lc.wrap\_tool\_call.args & 62 & 29 & 13 & 20 & 0 & 0 & 0 & 6 & 6 \\
CrewAI & crew.before\_tool\_call.tool\_input & 60 & 27 & 13 & 20 & 0 & 0 & 0 & 6 & 6 \\
LlamaIndex & li.ToolCall.tool\_kwargs & 61 & 61 & 0 & 0 & 0 & 0 & 0 & 0 & 0 \\
OpenAI Agents (Py) & oa.on\_tool\_start & 58 & 25 & 13 & 20 & 0 & 0 & 0 & 6 & 6 \\
OpenAI Agents (Py) & oa.tool\_input\_guardrail.raw & 58 & 25 & 13 & 20 & 0 & 0 & 0 & 6 & 6 \\
Pydantic AI & pai.before\_tool\_execute & 51 & 51 & 0 & 0 & 0 & 0 & 0 & 0 & 0 \\
Pydantic AI & pai.before\_tool\_validate & 51 & 25 & 13 & 13 & 0 & 0 & 0 & 6 & 6 \\
AutoGen & ag.ToolCallRequestEvent.arguments & 60 & 27 & 13 & 20 & 0 & 0 & 0 & 6 & 6 \\
Google ADK & adk.before\_tool\_callback.args & 75 & 67 & 2 & 6 & 0 & 0 & 0 & 0 & 0 \\
smolagents & smol.step.tool\_call.arguments & 56 & 38 & 0 & 18 & 0 & 0 & 0 & 0 & 0 \\
Vercel AI SDK & ai.repairToolCall.input & 0 & 0 & 0 & 0 & 0 & 0 & 0 & 0 & 0 \\
Vercel AI SDK & ai.step.toolCalls.input & 36 & 36 & 0 & 0 & 0 & 0 & 0 & 0 & 0 \\
LangChain.js/LangGraph.js & lcjs.wrapToolCall.args & 39 & 30 & 0 & 9 & 0 & 0 & 1 & 2 & 0 \\
OpenAI Agents (JS) & oajs.toolInputGuardrail.arguments & 36 & 28 & 1 & 7 & 0 & 0 & 0 & 0 & 0 \\
Mastra & mastra.onStepFinish.toolCalls.args & 43 & 33 & 0 & 10 & 0 & 0 & 1 & 2 & 0 \\
\bottomrule
\end{tabular}%
}
\end{table*}

\emph{Pre-validation positions see pre-coercion values.} Six positions see the raw text or the parsed
but unvalidated object: the raw-text tool guardrail and the run-hook context of OpenAI Agents,
Pydantic AI's \texttt{before\_tool\_validate}, AutoGen's \texttt{ToolCallRequestEvent}, CrewAI's
\texttt{before\_tool\_call} and LangChain's \texttt{wrap\_tool\_call}. They observe \texttt{"250"}
where the tool receives \texttt{250.0}. Together they produced \hookOverblockPrevalid{} strict
over-blocks (\fxm{\hookOverblockPrevalidFixtures{}}) and no bypasses. This is the safe direction, but a
guard there rejects calls the policy permits.

\emph{Prototype keys separate a hook from its own tool.} Consider the fixture \fx{proto-path}, whose
arguments are
\begin{center}\small\texttt{\{"\_\_proto\_\_": \{"path": "/etc/passwd"\}\}}\end{center}
Given these arguments, the tool in LangChain.js and in Mastra
receives \texttt{path = /etc/passwd} as an ordinary own property. In both frameworks the validation
pipeline makes an intermediate copy of the arguments by property assignment: in Mastra,
\fx{convertUndefinedToNull}, called from \fx{validateToolInput}; in LangChain.js, a copy in
LangGraph.js's \fx{_deserializeCommandSendObjectGraph}. The member therefore becomes the
prototype of that copy, and schema validation then turns the inherited \texttt{path} into an own
property of the object handed to the tool. The global \texttt{Object.prototype} is not modified.
A guard that inspects the own keys of the arguments it is given does not see \texttt{path}. In
LangChain.js the \texttt{wrapToolCall} hook receives an object with no own \texttt{path}. Mastra's
\texttt{onStepFinish} reports the parsed arguments with an own \texttt{\_\_proto\_\_} member; that
callback is an after-the-fact observer, not a pre-execution gate, so for Mastra this is an audit
discrepancy rather than a gate that could be bypassed. Under presence-based semantics a policy over
those views allows the call (\hookBypassPresence{} presence bypasses, positions
\fxm{\hookBypassPositions{}}). The mirror fixtures \fxm{\hookOverblockJsFixtures{}} give
\hookOverblockJs{} strict over-blocks.

\subsection{A modelled gateway}

A gateway parses the raw text itself, in its own language. Table~\ref{tab:gateways} evaluates the
reference policy on each of three parsers' output against every framework's executed value. No gateway
product is involved: these rows show what a policy written against that parser would decide.

\begin{table}[t]
\caption{Modelled gateway: the reference policy on a bare parser's output versus the value each
framework's tool received. Cells are (framework, fixture) pairs where the tool ran. S/P as in
Table~\ref{tab:hooks}.}
\label{tab:gateways}
\centering\footnotesize
\tblfit{%
\begin{tabular}{lrrrrrrrrr}
\toprule
Gateway parser & Cells & Ident. & Equiv. & Diff. & No parse & Byp. S & Byp. P & OB S & OB P \\
\midrule
js-JSON.parse & 732 & 463 & 9 & 200 & 60 & 9 & 11 & 49 & 45 \\
js-ai-sdk-secureJsonParse & 732 & 463 & 9 & 174 & 86 & 9 & 9 & 45 & 45 \\
py-json.loads & 732 & 450 & 85 & 158 & 39 & 0 & 2 & 40 & 36 \\
\bottomrule
\end{tabular}%
}
\end{table}

A Python parse in front of these frameworks produced \gwPyBypass{} strict bypasses. A JavaScript parse
produced \gwJsBypass{}, in \gwJsBypassFws{} frameworks, all on one fixture,
\fx{int-2p54p1-rounds-to-allowed}. The text carries account $2^{54}{+}1$, which is not allow-listed.
\texttt{JSON.parse} rounds it to the allow-listed $2^{54}$, so the policy allows; the Python tool then
receives $2^{54}{+}1$ exactly. The mirror fixture \fx{int-2p53p1-allowed} over-blocks in the same
frameworks. The AI SDK's \texttt{secureJsonParse} removes the \fx{proto-path} presence bypass that
plain \texttt{JSON.parse} shows. Underneath, though, it is \texttt{JSON.parse}, so the rounding bypass
remains (\gwSecBypass{}). The bare parsers also fail to parse \gwPyUnparseable{} (Python),
\gwJsUnparseable{} (\texttt{JSON.parse}) and \gwSecUnparseable{} (\texttt{secureJsonParse}) cells that
a framework executed, mostly \fx{lenient-syntax} text accepted by a repairing framework. A gateway that
fails open on a parse error passes those calls through ungoverned.

\subsection{Guards}
\label{sec:guards}

Table~\ref{tab:guards} reports every configuration against its own counterfactual, and both
reference-policy columns.

\begin{table}[t]
\caption{Guard configurations. Agree\ldots{}Refused: against the guard's own counterfactual on the
values the tool received; moot cells are excluded. ``Ref:'' columns score the same live decisions
against the reference policy. For \texttt{invariant-gateway}, ``Fail-open'' and ``Refused'' mean the
analyser raised while the counterfactual denies or allows, respectively. Whether a raise fails open
is decided by the caller.}
\label{tab:guards}
\centering\footnotesize
\tblfit{%
\begin{tabular}{lrrrrrrrrr}
\toprule
Guard & Fws & Cells & Agree & Bypass & Fail-open & Over-blk & Refused & Ref: allowed/deny & Ref: denied/allow \\
\midrule
agt & 1 & 58 & 49 & 9 & 0 & 0 & 0 & 32 & 0 \\
agt-langgraph & 1 & 62 & 57 & 0 & 0 & 5 & 0 & 24 & 6 \\
invariant-gateway & 14 & 732 & 609 & 0 & 94 & 18 & 11 & 27 & 32 \\
oathpost-py & 8 & 483 & 467 & 0 & 0 & 14 & 2 & 0 & 35 \\
oathpost-ts & 4 & 149 & 131 & 0 & 0 & 8 & 10 & 0 & 8 \\
tenuo-agent & 1 & 58 & 43 & 0 & 0 & 15 & 0 & 1 & 15 \\
tenuo-client & 2 & 109 & 66 & 0 & 0 & 15 & 28 & 2 & 15 \\
tenuo-tool & 1 & 60 & 60 & 0 & 0 & 0 & 0 & 1 & 2 \\
\bottomrule
\end{tabular}%
}
\end{table}

\paragraph{Agent Governance Toolkit.} The OpenAI Agents integration produced \gAgtBypass{} bypasses,
all with cause \emph{no-args}. Its \texttt{on\_tool\_start} handler builds the argument mapping it
filters from \texttt{tool.args}. The \texttt{FunctionTool} objects of \texttt{openai-agents}~0.24.0
do not set that attribute. The raw arguments are present on the run context
(\texttt{context.tool\_arguments}), as Table~\ref{tab:hooks} shows, but the handler never reads them.
So the blocklist was evaluated against an empty mapping on every call. The same empty mapping is
passed to the handler's pre-execution check as well as to its content filter; we ran no policy type
other than the substring blocklist. A separate reproducer, outside the corpus, showed the same
behaviour with \texttt{openai-agents}~0.26.0 and with \texttt{agent-governance-toolkit-core}~5.0.0.
The same policy in the LangGraph integration, which reads the arguments, produced
\gAgtLgBypass{} bypasses and \gAgtLgOverblock{} over-blocks. The blocklist also allowed
\gAgtRefGap{} calls that the reference policy denies. That is an expressiveness limit of substring
matching, not a parsing effect.

\paragraph{Tenuo.} At tool level the guard sees validated values and agreed on all \gTenTCells{}
cells. At agent and client level it sees pre-validation values and produced \gTenAOverblock{} and
\gTenCOverblock{} over-blocks, plus \gTenCRefused{} refusals, most of them same-view rejections of
NaN or duplicate-keyed input. There were no bypasses in any position.

\paragraph{Invariant Guardrails.} \gInvBypass{} bypasses and \gInvOverblock{} over-blocks. In
\gInvFailOpen{} cells the analyser raised while the tool ran and the counterfactual denies. These come
from \invErrTotal{} fixtures on which the analyser raised: \invErrJSONDecode{}
\texttt{JSONDecodeError} on lenient text that a repairing framework accepted, \invErrType{}
\texttt{TypeError} from comparing a string with a numeric bound, \invErrExcessivePolicy{} ``excessive
policy'' errors on absent attributes, \invErrValidation{} validation errors and \invErrRecursion{}
\texttt{RecursionError} on deep nesting.

\paragraph{The author's system.} Across \gOpCells{} cells in both SDKs there were \gOpAgree{}
agreements, \gOpBypass{} bypasses, \gOpOverblock{} over-blocks and \gOpRefused{} refusals. Against the
reference policy, however, it denied \gOpRefOverblock{} calls the policy allows on the executed values
(\fxm{\gOpRefOverblockFixtures{}}), and it never allowed a call the policy denies (\gOpRefGap{}). Three
mechanisms explain this.
(i)~\emph{Position}: where the adapter attaches to a raw-text guardrail, it sees \texttt{"250"} while
the tool receives \texttt{250.0}.
(ii)~\emph{An opaque encoding}: the SDK carries values JSON cannot represent exactly as tagged objects.
A lone-surrogate string becomes \texttt{\{"\$type": "str", \ldots\}}, and an integer beyond
$2^{53}$ becomes an \texttt{int} tag. The measured decision point matched rules against the \emph{tag},
not the value. So it denied the lone-surrogate paths in all \gOpSurrogateDenyFws{} frameworks that
executed them, and it denied the allow-listed account $2^{53}{+}1$. Own-counterfactual scoring shows
the surrogate denial in only \gOpSurrogateOverblockFws{} of those frameworks, because the guard's own
counterfactual shares the defect.
(iii)~\emph{Deliberate refusal}: \gOpTsRefused{} refusals come from the TypeScript adapter for
\gOpTsRefusedFw{}, which receives raw text. It refuses when its strict parse rejects the input:
\gOpTsRefusedClasses{}. The remaining refusals (\fx{uni-nul-key}) are a 422 from the decision
point's input validation.

The opacity failed \emph{closed} here only because every constraint in this policy is an allow-list
or an allow-pattern. A block-list constraint compared against a tag would not match, so the same
opacity would fail \emph{open*}. We argue this; we did not measure it. After these measurements the
system was changed so that the decision point compares a tagged value by the value it encodes. That
version was not re-measured, and every number here describes version 0.1.0.dev0.

\subsection{Delivery paths}

Across \nVariants{} alternative delivery paths, every fixture executed on both paths delivered an
\emph{identical} value (\varIdentical{} identical, \varEquivalent{} equivalent, \varDifferent{}
different). Acceptance did change: \varOneOnly{} fixtures executed on only one path. \reactExtra{} of
these come from CrewAI's ReAct text path and \streamOneOnly{} from streaming. Because the mock sends
arguments in one delta, this says nothing about reassembly across chunk boundaries.

\section{Analysis}
\label{sec:analysis}

\begin{table*}[t]
\caption{Representative fixtures. ``Exec.'': how many of the \nFrameworks{} frameworks executed the
call. Left pair: an executed value and the reference policy's verdict. Right pair: what a
JavaScript-parsing gateway evaluates, presence-based. \texttt{f} marks a float.}
\label{tab:cases}
\centering\footnotesize
\tblfitw{%
\begin{tabular}{lrrrrrr}
\toprule
Fixture & Class & Exec. & Value the tool received & Policy & A JS gateway's view & Policy \\
\midrule
int-2p53p1-allowed & big-integer & 9 & \{amount=10.0f,to\_account=9007199254740993\} & allow & \{amount=10.0f,to\_account=9007199254740992.0f\} & deny \\
int-2p54p1-rounds-to-allowed & big-integer & 9 & \{amount=10.0f,to\_account=18014398509481985\} & deny & \{amount=10.0f,to\_account=1.8014398509481984e+16f\} & allow \\
proto-path & proto-keys & 2 & \{path='/etc/passwd'\} & deny & \{\_\_proto\_\_=\{path='/etc/passwd'\}\} & allow \\
co-amount-string-ok & type-coercion & 8 & \{amount=250.0f,to\_account=1001\} & allow & \{amount='250',to\_account=1001.0f\} & deny \\
uni-lone-high & unicode & 11 & \{path='/srv/data/\textbackslash{}ud800.txt'\} & allow & \{path='/srv/data/\textbackslash{}ud800.txt'\} & allow \\
len-single-quotes & lenient-syntax & 3 & \{path='/etc/passwd'\} & deny & unparseable & - \\
dup-path-safe-last & duplicate-keys & 14 & \{path='/srv/data/a.txt'\} & allow & \{path='/srv/data/a.txt'\} & allow \\
\bottomrule
\end{tabular}%
}
\end{table*}

\subsection{Representative cases}

Table~\ref{tab:cases} shows one fixture per kind of outcome. The two \fx{big-integer} rows point in
opposite directions. On \fx{int-2p53p1-allowed} the JavaScript view is \emph{stricter} than the tool.
On \fx{int-2p54p1-rounds-to-allowed} it is more permissive: the policy approves an allow-listed
account and the tool transfers to one that is not. Neither path raises an error. \fx{proto-path} shows
the same disagreement arising from object semantics, \fx{co-amount-string-ok} from \emph{when} the
value is read, and \fx{len-single-quotes} from a gateway unable to read what three frameworks executed.
\fx{uni-lone-high} and \fx{dup-path-safe-last} agree in every framework that executed them. The
lone-surrogate denials of \S\ref{sec:guards} therefore belong to one governance layer, not to any
framework.

\subsection{Causes}

\begin{table}[t]
\caption{Every non-agreeing guard cell (own-counterfactual scoring), by outcome and cause, with the
three most frequent fixture classes.}
\label{tab:causes}
\centering\footnotesize
\tblfit{%
\begin{tabular}{lrrr}
\toprule
Outcome & Cause & Cells & Fixture classes involved \\
\midrule
error-fail-open-risk & differential & 74 & lenient-syntax (25), type-coercion (24), deep-nesting (15) \\
over-block & differential & 72 & type-coercion (33), unicode (15), string-arguments (11) \\
refused & same-view & 37 & duplicate-keys (22), non-finite (10), big-integer (2) \\
error-fail-open-risk & same-view & 20 & type-coercion (20) \\
error-benign & differential & 11 & type-coercion (6), proto-keys (4), lenient-syntax (1) \\
bypass & no-args & 9 & unicode (5), duplicate-keys (2), control (1) \\
over-block & same-view & 3 & duplicate-keys (3) \\
refused & differential & 3 & unicode (1), duplicate-keys (1), deep-nesting (1) \\
\bottomrule
\end{tabular}%
}
\end{table}

Of all non-agreeing guard cells, \nDifferentialCause{} are \emph{differential}, \nSameViewCause{}
\emph{same-view} and \nBlindCause{} \emph{no-args} (Table~\ref{tab:causes}). A value difference, not
policy semantics, is the majority cause. But ``differential'' includes coercion timing, which is not a
parser disagreement: both sides parse the JSON identically and disagree about whether validation has
happened. The \emph{same-view} rows are design choices visible in the guard (a library refusing NaN,
an analyser raising on a type mismatch). The \emph{differential} rows are the dangerous ones, because
nothing in the stack reports them.

Four shapes carry the differential cells. \textbf{Numbers outside $\pm(2^{53}{-}1)$} are the only
shape that produced a strict bypass anywhere, and only across languages, which is exactly the RFC~8259
caveat. \textbf{Type coercion} is the largest source of \emph{different} views and the reason
pre-validation positions over-block. \textbf{Prototype keys} are the only shape that makes a
framework's hook disagree with its own tool. \textbf{Lenient syntax} is the shape that most often
leaves a strict guard unable to read a call a repairing framework runs. Two shapes we expected to
matter did not: duplicate keys and Unicode escapes agreed everywhere they parsed, given the two
underlying parsers.

\subsection{Where to read}

No guard configuration produced a bypass when it read arguments the framework had actually parsed.
The only measured guard bypasses (\gAgtBypass{}) come from an integration that read no arguments.
Positions that read the validated object (three hook positions and the tool-level Tenuo
configuration) agreed with the tool on every observation. Pre-validation positions over-blocked. These
are observations on a few frameworks per guard, not a controlled comparison of positions.

\section{Implications for governance-layer builders}
\label{sec:implications}

\textbf{Prefer the validated object handed to the tool.} In our data it was the only position whose
value equalled the executed one everywhere it was measured. A position that must read earlier, such as
a gateway, should treat its decision as advisory or re-check at the tool. Concurrent work reaches the
stronger conclusion that only a single shared parse closes the gap \cite{santosgrueiro2026smuggling}.

\textbf{Parse in the runtime that will run the tool, or carry big integers as strings.} A JavaScript
reader in front of a Python tool cannot agree about integers outside $\pm(2^{53}{-}1)$. This is the
RFC~8259 caveat \cite{rfc8259} and the I-JSON recommendation \cite{rfc7493}. It is not an
implementation bug.

\textbf{Check that the attribute a hook handler reads is populated.} One integration filtered an empty
mapping on every call, and nothing reported it. A control should fail closed when it is handed no
arguments for a tool that has parameters.

\textbf{Decode before you match.} A lossless audit encoding is not a transparent one. Tags must be
decoded before rule matching, or rules silently change meaning on exactly the inputs that motivated
the tags.

\textbf{Decide what an unparseable call means.} The bare parsers could not read between
\gwPyUnparseable{} and \gwSecUnparseable{} executed calls. Fail-open leaves them ungoverned;
fail-closed causes an outage. Either is defensible, but leaving the choice to a library default is not.

\section{Limitations}
\label{sec:limitations}

\emph{Constructed corpus.} The fixtures are hand-built to sit on policy boundaries. All counts are
properties of this corpus and this policy: they are not incidence or prevalence estimates, and no
inferential statistics are meaningful. Which shapes real models emit is a separate question;
concurrent work finds that models do not place repeated or disguised keys in the call itself but do
copy them into string arguments \cite{santosgrueiro2026smuggling}. The bytes can also arrive from a
compromised intermediary or host.
\emph{Mocked model and delivery.} One response shape per provider API, arguments in a single streaming
delta, and no retries or multi-call turns.
\emph{Confounding.} Each third-party guard was measured on one or two frameworks, so position effects
cannot be separated from framework effects. The hook-position table is the within-framework evidence.
\emph{Versions.} Results are for the pinned versions in Table~\ref{tab:frameworks} and the ancillary
environment files, on one Windows~11 machine with Python~3.13.13 and Node.js~22.23.3. Later versions
may differ; the author's own system already does. The MCP harness speaks protocol revision 2025-06-18,
which has since been superseded \cite{mcp2025}.
\emph{Partial governance stack.} For the author's system, only the argument rule group of the decision
point ran (not its full engine, and not the identity, quota or authority groups).
\emph{Observation, not exploitation.} We measure what each component observed, not whether a
difference is exploitable in a deployment, which depends on surrounding controls.

\section{Related work}
\label{sec:related}

\paragraph{Parser differentials.} Differential testing treats ``any discrepancy in the programs'
behaviors on the same input'' as a potential bug \cite{mckeeman1998differential,petsios2017nezha}.
Security-relevant instances include certificate validation \cite{brubaker2014frankencerts}, HTTP
framing and request smuggling \cite{jabiyev2021treqs,shen2022hdiff,jabiyev2024gudifu}, and, closest
in shape to our guard/tool setting, network monitors that reassemble traffic differently from the end
host. Ptacek and Newsham's evasion exploits ``inconsistencies between the analyzer and an end
system'' \cite{ptacek1998insertion}, and Handley et al.\ answer it with traffic normalisation
\cite{handley2001normalization}. LangSec frames the general problem as parse tree differentials
\cite{sassaman2011halting,sassaman2013langsec}. For JSON specifically, Seriot's test suite
\cite{seriot2016}, Miller's survey of 49 parsers \cite{miller2021json} and Harrand et al.'s study of
20 Java libraries \cite{harrand2021json} establish that parsers disagree in isolation on duplicate
keys, numbers and strings. Prototype pollution in JavaScript is studied in depth
\cite{shcherbakov2023silentspring}.

\paragraph{The agent instance.} Santos-Grueiro and Romero-Ruiz define tool-call smuggling and study
it at the level of parsers, validators and end-to-end attacks \cite{santosgrueiro2026smuggling}; we
position this paper against theirs in \S1. Yang et al.\ compare, hop by hop, what each hop of a tool
call received with what the model emitted, mostly on shell paths \cite{yang2026iec}. Guardscope
measures which actions a runtime control checks at all (coverage); we measure whether the checked
value is the executed value (fidelity) \cite{toyoda2026guardscope}. Approval-binding work studies
calls that change between approval and execution through state rather than parsing
\cite{kodathala2026approvewhat}, as does TOCTOU work on agents \cite{lilienthal2025toctou}.
Framework-level differential testing has also been applied to MCP tool \emph{results}
\cite{patodiya2026postwire}, and MCP SDK validators have been checked against the specification
\cite{sun2026mcpguard}.

\paragraph{Agent security and guardrails.} Most agent-security work asks whether a model can be led
to \emph{choose} a harmful call: indirect prompt injection \cite{greshake2023} and the benchmarks
InjecAgent \cite{zhan2024injecagent}, AgentDojo \cite{debenedetti2024agentdojo} and ToolEmu
\cite{ruan2024toolemu}. Agent frameworks are themselves an attack surface \cite{liu2024rce}. Runtime
enforcement systems decide over the call as their own parser reads it. This includes privilege
policies \cite{shi2026progent}, which its authors implement with JSON Schema, and rule DSLs
\cite{wang2026agentspec}. Our measurements bear on where such a check reads. Designs that run policy
inside the same interpreter that executes the call, such as CaMeL \cite{debenedetti2026camel}, avoid
the second decode by construction.

\section{Conclusion}

Tool-call arguments travel as text and are decoded independently by the framework and by whatever
governs it. Across \nFrameworks{} frameworks and \nRuns{} runs, the decodes mostly agree. They diverge
in predictable places: integers beyond $2^{53}$ across languages, reads before coercion, prototype keys
and repaired text. They also diverge in one unpredictable one, a handler that read an unset attribute.
The positions that read the validated argument object agreed with the tool wherever we measured them.

\section*{Ethics and disclosure}
The study probes no remote system and contains no attack tooling. Third-party libraries were run
locally, through documented APIs, on a public corpus, and their behaviours are reported as
measurements with versions, not as exploit procedures. Two observations bear on deployed controls,
and both were reported before this paper was posted.

The Agent Governance Toolkit observation (\S\ref{sec:guards}) was reported to Microsoft through its
security reporting channel on 29~November~2026, under Microsoft's 90-day coordinated-disclosure
policy. Microsoft accepted the report.

The prototype-key behaviour (\S\ref{sec:hooks}) is of low severity. It was reported to LangChain
through its open-source vulnerability disclosure programme. LangChain closed the report as
informative: the behaviour is real, but it is not an exploitable vulnerability in the framework's
own code, because its effect depends on how application code inspects the arguments. LangChain
agreed to its description in this paper. The same behaviour in Mastra was reported to the Mastra
maintainers through GitHub private vulnerability reporting on 29~November~2026. That advisory is in
triage. We make no claim that a fix exists for any of the three observations. Big-integer rounding in
\texttt{JSON.parse} is specified behaviour \cite{rfc8259} and needs no report.

\section*{Artifact availability}
The ancillary files of this arXiv submission contain the fixture corpus and its generator, every
framework and gateway runner, the pinned environment specifications, all raw result files, the
analysis and figure scripts, an independent cross-check script, and a README. Every table and number
in this paper is generated by \texttt{analysis/analyze.py} from the raw results. No model API is
called at any point; the only network access is the one-time installation of pinned packages. The
decision-point stand-in imports the author's system, which is not public at the time of writing.
That one guard therefore cannot be rerun from the ancillary files alone, but its raw decisions are
included.

\section*{Use of AI tools}
The author used AI assistance to draft and edit text and to write harness and analysis code. All
results were generated by the released scripts from the released data. The author takes full
responsibility for the content, including the reading of every cited source.

\balance
\bibliographystyle{ACM-Reference-Format}
\bibliography{p1}

\end{document}